\documentclass[11pt]{article}

\usepackage[T1]{fontenc}
\usepackage[utf8]{inputenc}
\usepackage{lmodern}
\usepackage[margin=1in]{geometry}
\usepackage{microtype}
\usepackage{graphicx}
\usepackage{booktabs}
\usepackage{array}
\usepackage{textcomp}
\usepackage{enumitem}
\usepackage{xcolor}
\usepackage{caption}
\usepackage[hidelinks]{hyperref}

\newcommand{\code}[1]{\texttt{#1}}
\newcolumntype{L}[1]{>{\raggedright\arraybackslash}p{#1}}
\setlist{itemsep=0.15em,topsep=0.2em}
\makeatletter
\renewenvironment{thebibliography}[1]{\section*{References}\addcontentsline{toc}{section}{References}\small
  \begin{list}{}{\leftmargin=1.5em \itemindent=-1.5em \labelwidth=0pt \labelsep=0pt
    \itemsep=0.25em \parsep=0pt \def\makelabel##1{##1\hspace{0.5em}}}\sloppy}{\end{list}}
\makeatother

\hypersetup{pdftitle={Zeta: One Log, Many Consumers: A Database Family Built for AI Agents},pdfauthor={Gene Zhang}}

\title{\textbf{Zeta: One Log, Many Consumers}\\[0.3em]
\large A Database Family Built for AI Agents}
\author{Gene Zhang\\[0.2em]
\normalsize\href{mailto:genegzhang@gmail.com}{genegzhang@gmail.com}}
\date{December 2026}

\begin{document}
\maketitle

\begin{abstract}
AI agents are becoming a new kind of database user. They build and operate enterprise applications whose business data is as large as any, and they keep state of their own: they explore and back out, keep append-only records of what they did, run everywhere from a browser tab to a cloud fleet, and know the database interfaces in their training data. Zeta is a family of databases, written from scratch in Rust, built on one decision: transaction state lives in the log and in memory, never in the stored data, and the stores that serve reads, from the row store and its indexes to a columnar store for analytics, a change stream and branches of the whole database, are consumers of that log. This report describes the architecture that follows from the decision and how it serves two goals. For agents, versioned data gives branches that copy no data, a view of the past for as long as it is kept, and undo at the grain of a statement, a savepoint or a branch, behind PostgreSQL and MySQL interfaces, with agent memory (Zengram) and an agent-facing query language (Pipette) in layers above an engine that stays compatible. For scale, a commit on one shard is one append, no reader looks up another transaction's status on another node, nothing is left to clean up after commit, and isolating analytics from transactions becomes a choice of where a log consumer runs. We ground the agent requirements in a survey of production agent systems, compare where transaction state lives in Zeta and in Spanner, CockroachDB, YugabyteDB and TiDB, and say what the TLA+ models of its commit protocol have found. Each part is marked as built, designed or planned: this is a report on work in progress, and performance is left for later ones.
\end{abstract}

\begin{center}
\parbox{0.92\linewidth}{\small
\textit{Online analytical processing engines}; $\bullet$\,\textit{Computing methodologies}
$\rightarrow$ \textit{Intelligent agents}.

}
\end{center}

\section{Introduction}\label{sec:1}

\subsection{Agents are a new kind of database user}\label{sec:1.1}

Language-model agents now create databases, run long sessions against them, and increasingly operate them; in one cloud database service, agents create about four times as many databases as people do~\cite{Lakebase}. They meet databases in two roles. In the first, agents design, build and operate enterprise applications: orders, accounts, inventory, logs and events, business data in the volumes enterprise databases already hold, with the same need for transactions, analytics and scale-out, but with an agent rather than a person writing the schema, the queries and the migrations, and running the database. In the second, agents keep state of their own: memory, sessions, tool calls, the record of what they did. A database for agents has to serve both. The first is the larger by far today, and the second is growing fast: IDC expects more than a billion agents at work by 2029, forty times as many as in 2025~\cite{IDC-Agents}. A large company may soon run thousands of them, and each writes down its state, its steps and its results all day.

Agents use a database differently from the people and programs it was designed for. An agent explores: it tries a change, inspects the result, backs out and tries another, so it needs cheap, isolated copies of state that it can discard or merge. Its own record (sessions, tool calls, intermediate results) grows by appending, and the questions asked of that record are about history: what happened, in what order, and why. Agents run in many places, from a browser tab to a fleet of cloud workers, and an agent in a browser should not need a server to keep its state. Finally, an agent's working knowledge of databases comes from its training data, which means PostgreSQL and MySQL: a familiar interface is more useful to it than a better one it has never seen.

\subsection{Two decisions behind scaling and analytics}\label{sec:1.2}

Two long-standing problems in database systems each turn on one decision. Distributed SQL databases differ less in where they keep data than in where they keep \emph{transaction state}, the record of which transactions committed: in a distributed structure that other transactions must consult, or somewhere they never need to look. Hybrid transactional and analytical (HTAP) systems differ in \emph{how changes reach the other copies of the data}: by sharing one engine and one machine, or by shipping a stream of changes to a copy that runs elsewhere. Both are questions about the log.

\subsection{Thesis: one log, many consumers}\label{sec:1.3}

Zeta is a family of databases built on one decision: transaction state lives in the log and in memory, never in the stored data, and the stores that serve reads are consumers of the log. The row store that serves transactions, its secondary indexes, the full-text and vector indexes, the columnar store that serves analytics and the change stream that feeds external systems are all fed from the log, and a database branch is one more reading of the versions that this leaves behind. A commit on one shard is one append. (Data that does not come from the database's own transactions, such as external event streams and data already in a lake, enters by a separate path by design, \hyperref[sec:6.4]{\S6.4}; and catalog rows are written to the store directly today, \hyperref[sec:4.3]{\S4.3}.)

The report has two themes, and both follow from that decision. \textbf{For agents}, the log is what agents already produce and what they need from storage: their state is append-only, and exploration needs history and cheap branches, which versioned data already contains. \textbf{For scale}, a commit that touches one shard is one append with no coordination structure to write or consult, and analytics read their own consumer of the log, so separating analytical work from transactional work is a choice of where that consumer runs.

\begin{figure}[htbp]
\centering
\makebox[\linewidth][c]{\includegraphics[width=1.12\linewidth]{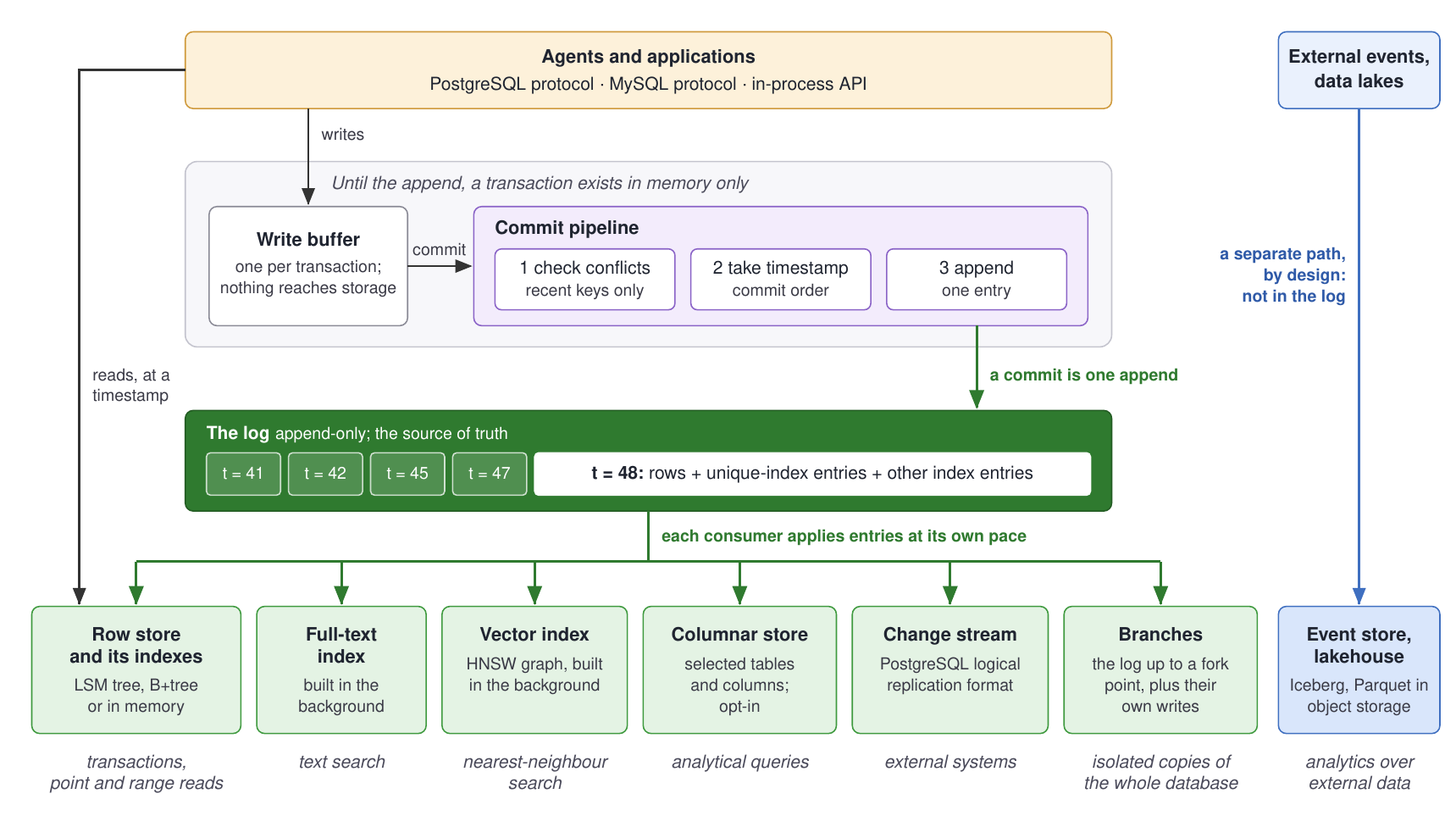}}
\caption{\textbf{One log, many consumers.} A transaction exists only in memory until the commit pipeline appends its writes to the log as one entry. Everything that serves reads is fed from that entry (the row store and its indexes, the full-text and vector indexes, the columnar store, the change stream, branches), and data from outside the database takes its own path to object storage. Three details are left out: on the LSM engine the committing session applies its own writes to the row store before it acknowledges (\hyperref[sec:4.3]{\S4.3}), the vector index writes its graph back to the log as further entries (\hyperref[sec:5.1]{\S5.1}), and catalog rows are written to the row store directly today (\hyperref[sec:4.3]{\S4.3}).}
\label{fig:1}
\end{figure}

\hyperref[fig:1]{Figure~1} shows the whole design.

\subsection{How we got here}\label{sec:1.4}

Zeta did not start as a database for agents. It started as an attempt to build a better alternative to CockroachDB and YugabyteDB, whose transactions pay for distributed machinery (a transaction record or status tablet, provisional writes in storage, and a cleanup pass after commit) that the common single-shard transaction does not need. The alternative is the oldest idea in the field. In a traditional single-server database such as DB2, the log decides: a transaction is committed when its commit record is in the log, the data pages may be behind, and restart brings them up to date by repeating the history the log holds, the method that ARIES made standard~\cite{ARIES}. No reader looks up a transaction's status in a table. Zeta keeps that arrangement and carries it to many consumers and many shards (\hyperref[sec:4]{\S4}, \hyperref[sec:7]{\S7}). The distributed goal remains a key objective (\hyperref[sec:7]{\S7}).

Zeta is written from scratch, in Rust, rather than built by modifying an existing database. Many cloud systems keep an existing engine and change what is under it: Aurora, AlloyDB, Neon and Lakebase keep the PostgreSQL or MySQL engine and replace its storage, and YugabyteDB runs PostgreSQL's query layer over its own distributed store. That route buys compatibility early, at the price of an architecture shaped by the engine it started from: a page-oriented store with a write-ahead log inside it, and transaction state kept where that engine kept it. Starting from scratch let us put the log at the center of the design from the start, at the price of building compatibility at the interface instead of inheriting it (\hyperref[sec:3.4]{\S3.4}).

The agent direction came from a survey. In March 2026 we studied how more than twenty production agent systems store their state (\hyperref[sec:2]{\S2}). The finding was that agents do need a database, but that the agent-specific part (memory with a lifecycle, sessions, context assembly) belongs in a layer above a general engine rather than inside it. That layer became Zengram~\cite{ZL-ZG}; the engine stayed compatible with PostgreSQL and MySQL (\hyperref[sec:3]{\S3}). Pipette, a query language designed for models to write~\cite{P}, followed.

Zeta is also the subject of a trial: whether a software factory of agents can build a large-scale software product, with Zeta as the product. The project has one human owner, who works on it part-time. A fleet of coding agents writes most of the code: it claims work from a shared task board, has each change read by an independent reviewing agent, and merges through continuous integration. As of December 2026 the engine is about 1.1 million lines of Rust source in 49 crates, with about as many lines of tests again, and more than 5,000 pull requests have been merged. The fleet coordinates through Zengram on Zeta, which it has done since July 2026: first over a Zeta server, and soon after through a Zengram hub, a server for the whole fleet that has its database in its own process, by way of zeta-embedded, Zeta as a library (\hyperref[sec:9]{\S9}). That hub is zeta-embedded's first production deployment, so the engine's first production user is the fleet that builds it, and the operations surface of \hyperref[sec:8]{\S8} is the one its builders use daily. This report makes no claim about the factory's productivity; it is a subject for a separate report.

\subsection{Contributions}\label{sec:1.5}

This is an architecture report, on work in progress. It contributes:

\begin{enumerate}
\item \textbf{Requirements from a survey} of production agent systems, mapped to database mechanisms and to the layer that provides each (\hyperref[sec:2]{\S2}, Tables~\hyperref[tab:1]{1} and~\hyperref[tab:2]{2}).
\item \textbf{A three-layer split}, engine, memory framework and agent-facing language, and the argument that compatibility with what models already know is the engine's first agent-facing feature (\hyperref[sec:3]{\S3}).
\item \textbf{One-log transaction state across form factors}, from a browser tab to a cluster, with the write path one level below what earlier reports described (\hyperref[sec:4]{\S4}).
\item \textbf{HTAP as one more consumer of the log}, which makes isolation between transactional and analytical work a placement decision (\hyperref[sec:5]{\S5}, \hyperref[sec:6]{\S6}).
\item \textbf{A comparison of where transaction state lives} in Zeta and in Spanner, CockroachDB, YugabyteDB and TiDB, and who has to consult it (\hyperref[sec:7]{\S7}, Tables~\hyperref[tab:4]{4} and~\hyperref[tab:5]{5}), including Zeta's own trade-offs.
\item \textbf{SQL as the agents' control plane}, with undo at three grains: a statement, a savepoint, a branch (\hyperref[sec:8]{\S8}).
\item \textbf{Form factors matched to where agents run} (\hyperref[sec:9]{\S9}).
\item \textbf{Models in TLA+} of the commit protocol and of OpenRaft's extensions to Raft, and the errors that they have found (\hyperref[sec:10]{\S10}).
\end{enumerate}

No single mechanism here is new. Log-centric storage, transaction state decided in a shared log, log-fed analytical replicas, copy-on-write branches and timestamp-ordered multi-version concurrency control (MVCC) all have prior art, which \hyperref[sec:11]{\S11} credits. The claim is what they buy together, in one engine, across all of these form factors.

\subsection{What this report is not}\label{sec:1.6}

It is not a performance paper. Where a number appears, it supports an architectural claim (what a mechanism costs, or that a cost does not grow) and is stated with its conditions. Throughput comparisons with other systems are left for later. The in-browser form factor and the memory framework on it are described in~\cite{ZL} and~\cite{ZL-ZG}; please refer to them for details.

\section{What agents need from a database}\label{sec:2}

\subsection{The survey}\label{sec:2.1}

The first of the two roles in \hyperref[sec:1.1]{\S1.1}, enterprise applications that agents build and run, needs what enterprise databases already provide: transactions, analytics, scale, compatibility. What is new is who uses them. The second role, agents' own state, needed study, because no common practice existed for it. We read the storage layer of production agent systems in seven categories: command-line coding agents, multi-agent frameworks, autonomous coding agents, research agents, multi-channel personal assistants, AIOps and operations agents, and agent memory systems (\hyperref[tab:1]{Table~1}). For each we recorded what it stores, where, and how it queries it, and we counted a pattern as recurring when at least four systems showed it. For closed products the source is their public documentation. The survey was done in March 2026 and refreshed against the agent landscape in October 2026.

\begin{table}[htbp]
\centering
\caption{\textbf{Systems surveyed.}}
\label{tab:1}
\footnotesize
\setlength{\tabcolsep}{0.008\linewidth}
\renewcommand{\arraystretch}{1.12}
\begin{tabular}{@{}L{0.24\linewidth}L{0.34\linewidth}L{0.37\linewidth}@{}}
\toprule
\textbf{Category} & \textbf{Systems} & \textbf{How they store state} \\
\midrule
CLI coding agents & OpenCode, Claude Code & SQLite with an ORM; append-only JSONL files \\[0.25em]
Multi-agent frameworks & LangGraph, CrewAI & checkpoint tables and a store; LanceDB, ChromaDB and SQLite \\[0.25em]
Autonomous coding agents & Codex CLI, Devin & compressed JSONL with an SQLite index; cloud databases and VM snapshots \\[0.25em]
Research agents & STORM, GPT Researcher & file artifacts with an embedding index; a JSON report store \\[0.25em]
Personal assistants and wrappers & OpenClaw, NemoClaw & SQLite, one database per agent (JSON files before that); JSON files with migration snapshots \\[0.25em]
AIOps and operations agents & Keep, Dynatrace Davis, Datadog Bits AI, HolmesGPT, kagent, k8sgpt, Shoreline, PagerDuty, BigPanda, Moogsoft & relational stores with rule engines, topology graphs, pgvector, or no state \\[0.25em]
Agent memory systems & Letta, Mem0, Zep and Graphiti, LangGraph Store, CrewAI Memory & tiered memory, automatic extraction, temporal knowledge graphs \\
\bottomrule
\end{tabular}
\end{table}

\subsection{What we found}\label{sec:2.2}

Seven patterns appeared in four or more systems:

\begin{enumerate}
\item \textbf{Append-only event streams.} Conversations and actions are recorded by appending; several systems are event-sourced in all but name.
\item \textbf{Tiered context.} Every system that keeps a conversation handles a context window that overflows, by summarizing, pruning or retrieving from colder tiers.
\item \textbf{Cross-session knowledge}, scoped by user, project or agent, with some notion of importance that decays.
\item \textbf{Tool calls as records}, though their structure ranges from typed state machines to free text.
\item \textbf{Permission and safety gates}, from allow/deny lists to graduated, history-aware policies.
\item \textbf{Sub-agents running in parallel}, isolated by child sessions, subgraphs or whole virtual machines.
\item \textbf{Hybrid retrieval}: vector similarity alone is not enough; systems combine it with full-text search, recency and importance.
\end{enumerate}

Against these, the storage the systems actually use is web-application storage: SQLite tables, JSON files, a cache, and a vector database beside them. Four gaps recur. History is a flat list, although agents branch and backtrack. Tool calls and their effects are buried in opaque payloads, so ``which files did the agent change, and why'' means replaying a conversation. Relationships (sessions spawning sub-agents, facts derived from turns, services depending on services) need a separate graph store. And the pieces live in different systems with no common point of consistency.

\subsection{From needs to mechanisms}\label{sec:2.3}

\hyperref[tab:2]{Table~2} lists each need, the mechanism that serves it, the layer that owns it, and where this report discusses it.

\begin{table}[htbp]
\centering
\caption{\textbf{Needs, mechanisms and layers.}}
\label{tab:2}
\footnotesize
\setlength{\tabcolsep}{0.008\linewidth}
\renewcommand{\arraystretch}{1.12}
\begin{tabular}{@{}L{0.26\linewidth}L{0.42\linewidth}L{0.13\linewidth}L{0.13\linewidth}@{}}
\toprule
\textbf{Need} & \textbf{Mechanism} & \textbf{Layer} & \textbf{Where} \\
\midrule
enterprise applications built and run by agents: business data at volume & a general, compatible relational engine; analytics isolated from transactions; scale-out; a separate path for external events and lake data & engine & \hyperref[sec:3]{\S3}, \hyperref[sec:6]{\S6}, \hyperref[sec:7]{\S7} \\[0.25em]
append-only history; what happened, in order & the log; MVCC history & engine & \hyperref[sec:4]{\S4} \\[0.25em]
explore, back out, try again & branches; savepoints; statement-level undo & engine & \hyperref[sec:5]{\S5}, \hyperref[sec:8]{\S8}, \cite{ZL} \\[0.25em]
parallel sub-agents on shared state & concurrent snapshot transactions; serializable, and row locks, on request & engine & \hyperref[sec:4]{\S4}; snapshot isolation in~\cite{ZL} \\[0.25em]
hybrid retrieval & vector (HNSW), full-text and inverted (GIN) indexes, graph queries (SQL/PGQ), in one engine and one transaction & engine; ranking in Zengram & \hyperref[sec:3]{\S3}, \cite{ZL-ZG} \\[0.25em]
provenance; knowledge that fades & links from facts to the turns that produced them; importance decay and supersession & Zengram over the engine & \cite{ZL-ZG} \\[0.25em]
context under a token budget & context assembly over memory tiers & Zengram & \cite{ZL-ZG} \\[0.25em]
queries that are right, not just runnable & a language with data checks in the query's snapshot & Pipette & \hyperref[sec:3]{\S3}, \cite{P} \\[0.25em]
operate without a shell & SQL as the control plane & engine & \hyperref[sec:8]{\S8} \\[0.25em]
live next to the agent & one engine compiled to several form factors & engine & \hyperref[sec:9]{\S9}, \cite{ZL} \\
\bottomrule
\end{tabular}
\end{table}

Two of these are not database features in the usual sense, but they matter. Where agents run is a deployment property, but it decides whether an agent can keep its state at all: an agent in a browser tab should not need a server for its memory. What models already know is a property of the interface, but it decides how much of the engine an agent can use correctly.

\section{Three layers: an engine, a memory framework, a language}\label{sec:3}

\subsection{Why the engine stays compatible}\label{sec:3.1}

Enterprise applications that agents build are ordinary applications: their data is business data, their tools are the drivers, ORMs and migration tools of PostgreSQL and MySQL, and they must be able to move from, or live beside, the databases they replace. The survey's systems reach for PostgreSQL, SQLite and their extensions for the same reason, because their developers know them; models are in the same position, at larger scale. An engine that speaks PostgreSQL's dialect and wire protocol is usable by an agent from its first query, works with the drivers, ORMs and tools the agent's host already has, and lets an existing application move to it with few changes. Putting agent-specific semantics into the engine (a ``memory'' type, a session primitive) would have bought little that a schema cannot express and would have moved the engine away from what models know. So the engine is a general relational database with the indexes agents' data needs (vector, full-text, inverted, graph queries over relational tables) and the transactional features exploration needs (snapshot isolation, serializable on request, savepoints, branches), behind PostgreSQL and MySQL interfaces.

\subsection{What belongs in Zengram}\label{sec:3.2}

Zengram is a memory and coordination framework built as a schema and logic over ordinary SQL~\cite{ZL-ZG}. It owns what is specific to agents: knowledge with confidence, importance and decay; sessions, turns and tool calls as data; provenance links from facts to the turns that produced them; and assembling context within a token budget. \cite{ZL-ZG}~\S3.3 argues why that memory should sit on a transactional SQL engine rather than beside a vector store and a document store: a recall, a turn and the facts extracted from it commit in the same engine, under the same snapshot isolation. Zengram needs nothing from the engine that another application could not use. The same split serves a fleet. A Zengram hub, an MCP and HTTP front end over a Zeta database (in process, or a Zeta server), gives a fleet of coding agents shared memory and coordination (a task board with leases, file reservations, a code graph).

\subsection{Pipette: a language for model authors}\label{sec:3.3}

Pipette is a pipeline query language compiled to PostgreSQL SQL~\cite{P}. Its relationships come from declared foreign keys, SQL's silent defaults (ties at a limit, nulls in comparisons and sorts, window frames) become explicit policies, and checks that depend on the data run against the data, in the same snapshot as the query, before an answer is returned. Its evaluation found parity with SQL rather than an improvement: three current Claude models wrote it as accurately as SQL, and the structural mistakes its rules target turned out to be rare in their SQL. A 4-billion-parameter model, which wrote Pipette poorly at first, reached parity with SQL after training on it. Because it compiles to PostgreSQL SQL and runs its checks and its query in one repeatable-read transaction, it runs on Zeta unchanged. Zeta is Pipette's planned native target.

\subsection{Two wire protocols, one engine, one stated boundary}\label{sec:3.4}

One database serves both the PostgreSQL and the MySQL wire protocol, over one catalog and one executor, so clients of either address the same tables. The intended use is migration: keep a legacy application on the MySQL protocol, build new work against PostgreSQL, and move one application at a time. The hard part is not syntax but semantics that reach the keys. MySQL's case-insensitive collations are the example: case-insensitivity decides which values a unique key accepts, which child rows a foreign key matches, and the order of an index. Zeta treats a string collation as a property of each column, as TiDB does, not of the session reading it: a column created through MySQL as case-insensitive compares, sorts, deduplicates and enforces uniqueness case-insensitively from a PostgreSQL session too, and a PostgreSQL column stays byte-exact from a MySQL session. A database whose columns all use the default collation skips this work. Compatibility is still at the level of syntax and observable results, not identity: the differences that remain are documented. Most statements outside the supported region are refused rather than approximated: a stored procedure in MySQL's own language or an XA transaction is an error. A few are accepted and behave differently, and those are documented too: \code{PARTITION BY} in a MySQL \code{CREATE TABLE}, for example, creates an ordinary table, because Zeta divides tables by itself.

A third interface is for analytics: Spark SQL, over the REST interface of Databricks' SQL warehouses, so that tools made for data in a lake can query Zeta as well (\hyperref[sec:6.4]{\S6.4}). It is in the analytical build of the server.

\section{The log is the truth}\label{sec:4}

\cite{ZL}~\S3.2 describes the core at the level a browser user needs: a transaction reads at a timestamp over a versioned log, writes are checked for write-write conflicts at commit, and several transactions can be open at once on one thread. This section goes one level down, to the write path that every form factor shares.

\subsection{The commit path}\label{sec:4.1}

A transaction takes a read timestamp from the timestamp oracle when it begins. Its writes are buffered in memory; nothing reaches storage while it runs. At commit, the commit pipeline does three things under a short lock, all in memory: it checks the write set (and, for a serializable transaction, the read set) against a conflict index of recently committed keys; it takes a commit timestamp; and it appends the transaction's writes to the log as one entry (\hyperref[sec:4.6]{\S4.6} covers transactions that are too large for this). A transaction can also ask for row locks, which come before this check and do not replace it (\hyperref[sec:4.7]{\S4.7}). \hyperref[sec:10]{\S10} has the model of this step. Durability waits happen outside that lock, and concurrent commits share them (group commit). By default the log is flushed to disk every five milliseconds, so a crash can lose the last commits acknowledged within that window; with synchronous commit each batch is flushed before it is acknowledged.

The conflict index holds keys, not data, and is pruned by the oldest snapshot still in use rather than by a time window. Nothing in it is durable, so nothing in it needs recovery or cleanup.

\subsection{Three classes of write in one entry}\label{sec:4.2}

A transaction's log entry carries three classes of write. Primary rows are conflict-checked. Entries of unique indexes are conflict-checked too, with one addition: two transactions inserting the same unique value write different index keys, because the row's key is part of the index key, so each unique-index write also registers a \emph{claim} on the value alone, and the claims are where two such transactions meet. Entries of non-unique indexes are not conflict-checked. All three classes travel in the same entry, so a row and its index entries become visible together or not at all. On one node, then, an indexed write is one append; \hyperref[sec:7]{\S7} says what is different, today, in a cluster.

\subsection{Materialization}\label{sec:4.3}

The log is the truth; the stores are views of it. The principle is that of write-ahead logging, and the difference from ARIES~\cite{ARIES} is in what the log holds and who reads it. There, changes of transactions still running may reach the log and the data pages, so restart repeats history and then undoes the losers, and the log's main reader is recovery. Here a transaction enters the log only when it commits, so there is nothing to undo. (A transaction across shards first logs that it is prepared, \hyperref[sec:7.4]{\S7.4}; the stores take nothing from that record until the decision.) Restart is the same work as normal running, continued from where the store stopped, and recovery is one of the log's many readers.

Each committed entry is materialized into the multi-version store, as versions keyed by the commit timestamp. Materialization runs in parallel across tables and partitions, by a pool of workers, the applier. On the LSM engine the committing session applies its own already-decoded writes before it acknowledges, and on the B+tree engine (\hyperref[sec:4.4]{\S4.4}) it does so while few sessions are connected, so the common case does not re-read the log. Either way, data rows and index entries are written to the store only from appended log entries, and an applied watermark says how far the store has caught up. There is no write-ahead log inside the store: on restart, the store's durable watermark says where to resume, and the log is replayed from there. There are two exceptions. One is an optional bulk load (\hyperref[sec:4.6]{\S4.6}). The other, today, is the catalog: when a schema change commits, its catalog row is written to the store directly, beside a catalog entry in the log.

Data rows, index entries and catalog rows share one visibility rule: a version is visible at a read timestamp if it committed at or before it. With \hyperref[sec:4.2]{\S4.2}, this is why an index entry visible at some timestamp always has its row visible too, and index-only reads need not check the base row.

\subsection{Storage engines are interchangeable views}\label{sec:4.4}

Because the store is rebuilt from the log, the storage engine under it can be exchanged. Zeta has two persistent engines, because no one structure is best at both writing and reading.

The first, the server's default, is a log-structured merge tree (LSM), a structure optimized for writes. Its cost on the read side is well known: a lookup may have to visit several sorted runs, and the merging that keeps their number down competes with the reads, so read latency has a long tail. The two costs trade against each other, and much work has gone into easing the trade. Jungle, for example, an engine built by the author's former team at eBay, replaces the sorted runs with copy-on-write B+trees, so that merging can be put off without making lookups dearer~\cite{Jungle}.

The second, Quartz, takes the other side. It is a copy-on-write B+tree over a buffer pool the database manages itself. A lookup walks one tree whatever has been written lately, there is no compaction to run into, and old versions are reclaimed in small, paced steps. We call it the premium engine: it is for applications that need read latency to be steady, and it is zeta-embedded's default. What makes a second engine affordable is the log. Quartz needs no write-ahead log and no undo of its own, because a crash is repaired by replaying the log from its last checkpoint, and one writer at a time is enough, because what it writes is already committed and ordered.

Two in-memory engines serve the browser and tests; they keep nothing across a restart (the browser persists by snapshots~\cite{ZL}~\S5). All present the same multi-version interface, branching and indexing work the same over each, and the persistent engines recover by replaying the log.

\subsection{What a commit costs, by construction}\label{sec:4.5}

A transaction that commits on one node makes one durable write on its commit path: its log entry (the store's own flushes and checkpoints come later, in batches). It leaves nothing in storage that a later pass must resolve, and no reader ever meets an uncommitted write, because uncommitted writes never leave the transaction's buffer. The price is paid elsewhere, and \hyperref[sec:5.4]{\S5.4} states it: a reader waits until the store has caught up to its snapshot. Old versions are collected once no open snapshot and no branch needs them; an operator who wants a longer view of the past sets a time for which they are kept.

\subsection{Large and long transactions}\label{sec:4.6}

A transaction's read set and write set are kept in memory. That is simple and fast for short transactions, but real applications also have some that touch more data than memory holds, or that stay open for a long time.

\textbf{Reads.} Under snapshot isolation, the default, a transaction keeps no record of what its queries read. A serializable transaction does, and its commit fails if another transaction has changed any of it since. It does not keep the rows, only the keys and the ranges of the primary key that its statements asked for, and this includes the search an \code{UPDATE} or \code{DELETE} does itself. The conflict index is ordered by key, so it can check a range as well as a single key, and a range also catches rows that others inserted into it; FoundationDB checks reads the same way~\cite{FDB}. When there are too many ranges, neighbouring ones are joined into wider ones; PostgreSQL makes its predicate locks coarser for the same reason~\cite{PG-SSI}. The read set then stays small however much a transaction reads, and only the transactions that read the most lose precision.

A search by any other column is recorded with its condition. At commit the rows that others have changed since are compared with it, as they were and as they are now, and a row that met the condition before or meets it now is a conflict. HyPer checks reads in the same way~\cite{HyPer-MVCC}. So two serializable transactions that find different rows of one table can both commit, with an index and without one. The condition is kept where it has the same meaning at any time. A search by a function of a column, for example, is still a read of the whole table. A join that looks its rows up by an index has read the rows with the values that it looked up. Conditions are compared for PostgreSQL sessions on one node; on a branch, in a MySQL or Spark session, or in a commit across nodes, a search by another column is still a read of the whole table. Snapshot isolation is not affected. The rule is stricter than PostgreSQL's, which refuses a transaction only when it finds a dangerous pattern among the conflicts; in return, a read leaves nothing in shared memory.

\textbf{Writes.} The write set has a limit, which the operator can change: by default 1 GiB per transaction in the server and 64 MiB in the embedded and browser builds. A statement that goes past it fails with an error that names the limit. Limits of this kind are common in systems that check conflicts at commit: FoundationDB allows a transaction 10 MB of affected data and five seconds~\cite{FDB-LIM}, and Aurora DSQL 10 MiB, 3,000 rows and five minutes~\cite{DSQL-LIM}. A system that writes provisional values into its storage while a transaction runs, as YugabyteDB does, does not have to hold them in memory; the status lookups and the cleanup in \hyperref[tab:5]{Table~5} are what it pays for that.

\textbf{Bulk loads.} These take another path. A \code{COPY} outside a transaction block commits as it goes, at most 50,000 rows at a time, so its size is not limited by memory. If it fails halfway, the rows already committed stay, and the error says how many there are; PostgreSQL would keep none. Inside a transaction block, or into a table with insert triggers, a \code{COPY} is all or nothing, within the limit above. An optional fast load writes the rows directly to the store, without the log, and makes them durable with one checkpoint at the end. It is used only when no other consumer needs those rows from the log.

\textbf{One large atomic transaction.} The design for this case is to spill to the log. When a transaction passes the limit, its writes go to the log in chunks marked as not yet committed, and only their keys stay in memory. The commit is still one small record. Consumers skip the chunks until that record arrives, and then read them back. The log then holds writes of transactions that are still running, as it does in ARIES, but the stores do not, so there is still nothing to undo. This is yet to be built.

\textbf{Long transactions.} An open transaction keeps old row versions from being collected, as in any multi-version database, and here it also keeps every key committed since it began in the conflict index. A statement can be given a time limit, and so can a whole transaction and the time that it waits for its client; as in PostgreSQL, the session ends when either of the last two limits is exceeded. (The last two are for PostgreSQL sessions.) For a change that takes hours, a branch (\hyperref[sec:5.3]{\S5.3}) is the better place: the work is committed there in small transactions and merged once, with conflict detection. A branch also holds old row versions, but nothing in the conflict index. The merge itself is one transaction, held in memory, to which the write limit does not apply.

\subsection{Optimistic and pessimistic, side by side}\label{sec:4.7}

A check at commit is optimistic: nobody waits, and that is the best choice while transactions seldom want the same rows. When they do, one of them commits and the others have done their work for nothing. For an agent that has spent minutes on a change, waiting is often better than starting over.

So a transaction can choose. \code{BEGIN} is optimistic. \code{BEGIN PESSIMISTIC} takes a lock on each row that the transaction writes or selects \code{FOR UPDATE} or \code{FOR SHARE}, and on each unique value that it writes, and another such transaction that wants the same waits. A deadlock is found by following who waits for whom, and the youngest transaction in the cycle is refused. TiDB offers the same choice, with locks as its default~\cite{TiDB-PESS}.

The two kinds run side by side on the same rows, because a lock decides only who waits. What may commit is decided by the conflict check of \hyperref[sec:4.1]{\S4.1}, for a transaction with locks as for one without. An optimistic transaction does not stop at a lock, and if it commits a change to a locked row first, it is the one with the lock that is refused. Among transactions that all take locks, a statement at \code{READ COMMITTED} that has waited goes on with the row as the other left it, and commits; under snapshot isolation, a row that has changed since the snapshot is a conflict, as it is in PostgreSQL.

The locks are transaction state too, and they stay where \hyperref[sec:1.3]{\S1.3} puts it: in memory, on the node that runs the transaction. They are never written to the log or to the stores, so a crash leaves none behind. In a cluster, transactions that run on different nodes do not wait for each other's locks; they meet at the check at commit.

\code{FOR UPDATE SKIP LOCKED} works in both kinds. It gives each of many workers a different row, which makes an ordinary table a queue of tasks for a fleet of agents. The server can also watch which rows cause the most conflicts, and take locks for those rows on its own; this is built and off by default.

\section{Many consumers of one log}\label{sec:5}

\subsection{The consumers}\label{sec:5.1}

The multi-version row store is the first consumer of the log. \hyperref[tab:3]{Table~3} lists all of them, with branches as the last row: a branch does not follow the log, it reads it as of a point in time.

\begin{table}[htbp]
\centering
\caption{\textbf{Consumers of the log.}}
\label{tab:3}
\footnotesize
\setlength{\tabcolsep}{0.008\linewidth}
\renewcommand{\arraystretch}{1.12}
\begin{tabular}{@{}L{0.18\linewidth}L{0.3\linewidth}L{0.26\linewidth}L{0.2\linewidth}@{}}
\toprule
\textbf{Consumer} & \textbf{Reads} & \textbf{Serves} & \textbf{Status} \\
\midrule
row MVCC store (LSM or B+tree) & every entry & transactions, point and range reads & built \\[0.25em]
secondary and unique indexes & index writes of each entry & lookups; uniqueness & built (same store) \\[0.25em]
full-text index & the writes that the row store has applied, queued for each index & text search & built (in the browser, a GIN index in the row store) \\[0.25em]
vector (HNSW) index & a queue filled at commit; its worker commits graph edges as new log entries & nearest-neighbour search & built \\[0.25em]
columnar store & entries of selected tables and columns & analytical queries (\hyperref[sec:6]{\S6}) & built, opt-in, on the node that takes the writes \\[0.25em]
change stream & committed main-line entries (branch writes are skipped) & logical replication to external consumers (PostgreSQL \code{pgoutput}) & built, single node \\[0.25em]
branches & the log up to a fork point, plus their own writes & isolated copies of the whole database & built, single node \\
\bottomrule
\end{tabular}
\end{table}

\subsection{What being a consumer buys}\label{sec:5.2}

Apart from the row store, the consumers are off the commit path: a commit appends and returns, and they catch up. (The row store is partly on it by default, because the committing session often applies its own writes before it acknowledges, \hyperref[sec:4.3]{\S4.3}.) Consumers report their progress as watermarks; for the row store an agent can read the applied and current timestamps side by side (\hyperref[sec:8.1]{\S8.1}). And a consumer can run in a different place: on the committing thread, on a pool of workers, or, for the columnar store, on another node, a placement that is designed and yet to be built (\hyperref[sec:6.3]{\S6.3}). A slow consumer delays its own readers, not the commit.

\subsection{Branches, briefly}\label{sec:5.3}

Branching is Zeta's versioning applied to a whole database: a branch is a fork timestamp over the shared log plus the branch's own writes. See~\cite{ZL}~\S3.6 for details. Since~\cite{ZL}, branching has reached every storage engine and every interface: both wire protocols, the embedded API and its C binding. On the persistent engines a branch's reads of a range it has written go through one cursor that merges the parent's data as of the fork with the branch's own writes. A branch can be rebased onto a newer main, created as of a past timestamp, given a lifetime, and merged back with conflict detection (a key main changed since the fork, a unique value both sides claimed, or a schema change on main the branch's data no longer fits). Serializable transactions work among the sessions of one branch; full-text, vector and inverted indexes work on a branch; and analytical queries can read one through the row data. Schema changes on a branch are limited to tables the branch itself created; altering or indexing a table of main from a branch is refused, as are nested branches. A deployment of several nodes refuses branching. Creating a branch copies no data: it records a fork timestamp, makes one pass over the tables' index lists, waits for the store to reach the fork point, and is made durable by a checkpoint.

Branching for agents is active work across the industry (Neon, Lakebase, Dolt) and in research; \hyperref[sec:11]{\S11} credits it. We claim no novelty for it. What the log contributes is that branches are not a separate storage mechanism: they are one more reading of the versions the engine already keeps.

\subsection{What it costs}\label{sec:5.4}

The price of asynchronous consumers is freshness. A reader whose snapshot is newer than what a consumer has applied must either wait or be served from somewhere else. For the row store, by default every new snapshot waits until the store has applied every commit below it, so a session reads its own writes and everyone else's; a session may instead read at the applied watermark, which is as fresh as the store is. The session that commits often applies its own writes (\hyperref[sec:4.3]{\S4.3}), which makes the default wait short in the common case, but it is a real cost. A text search has its index catch up to the snapshot first. A vector search looks at the graph and compares the rows that are not in it yet one by one, so it too finds what has just been committed.

For the columnar store, an analytical query whose snapshot the store has not reached waits a bounded time and then falls back to the row engine rather than return a stale answer (\hyperref[sec:6]{\S6}).

\section{HTAP with isolation}\label{sec:6}

\subsection{Three ways to put analytics next to transactions}\label{sec:6.1}

Systems that serve both transactions and analytics over the same data take one of three shapes. Some keep a columnar copy \emph{inside} the transactional system: Oracle Database In-Memory keeps a dual row and column format in one instance, consistent through its transaction journal; SQL Server adds columnstore indexes to its disk-based and in-memory tables~\cite{SQLServer-HTAP}; AlloyDB's columnar engine keeps selected columns in memory in columnar form, on the primary or on read-pool instances. Some design \emph{one engine} for both, as HyPer does. And some feed a \emph{separate replica} from the transactional log, so the analytical copy runs in its own resource domain: TiDB's TiFlash replicates as a Raft learner into a columnar format~\cite{TiDB-HTAP}, and F1 Lightning follows the change data of F1 and Spanner tables~\cite{F1-Lightning}. Zeta is in the third family, and TiFlash is the closest prior design. One difference is the feed: TiFlash learns each region's Raft log, while Zeta's columnar store reads the transaction log, the one that the row store is built from.

\subsection{The columnar store as one more consumer}\label{sec:6.2}

In Zeta the columnar store is a consumer of the log like the others (\hyperref[sec:5]{\S5}). It mirrors selected tables, and selected columns of them, into a columnar format with zone maps and per-segment deletion vectors. It is updatable and multi-versioned: an update or delete is a version with a commit timestamp, not a last-writer-wins overwrite, so an analytical query reads a consistent snapshot and can join row-store and columnar data at one read timestamp. A newly selected table is bootstrapped from the row store and then followed from the log; schema changes to a mirrored table follow it; and the store recovers from its own checkpoint plus the log.

Analytical queries are routed to it automatically. If the store has not reached the query's snapshot within a bounded wait, the query runs on the row engine instead: with the default settings, a slower answer, never a stale one. (An optional hybrid mode reads the columnar data as of what it has applied and the rest from the row store.)

\subsection{Isolation is a placement choice}\label{sec:6.3}

\begin{figure}[htbp]
\centering
\makebox[\linewidth][c]{\includegraphics[width=1.12\linewidth]{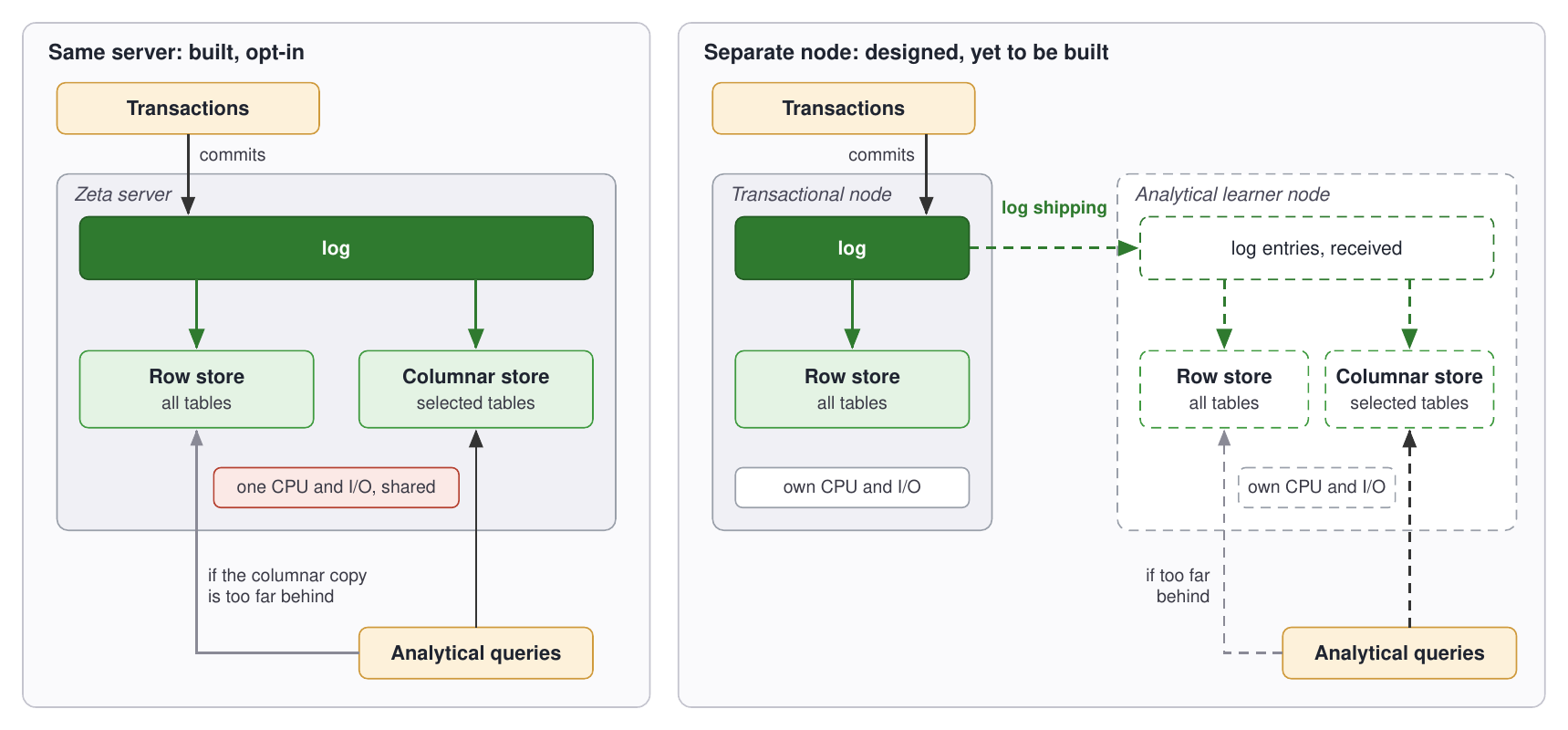}}
\caption{\textbf{Two placements of the columnar store.} Left, built: transactions and analytics share one server. Right, designed and drawn dashed: a learner node receives the log and keeps its own copy of the row store beside the columnar one, so an analytical query that cannot wait for the columnar copy falls back without returning to the transactional node.}
\label{fig:2}
\end{figure}

Because the columnar store is fed from the log rather than from the transactional engine's internals, it can run where it is convenient. In the same process, analytics share the machine with transactions (\hyperref[fig:2]{Figure~2}, left), which is simple and costs the write path: the server therefore starts with the transactional engine only, and analytics are opt-in. On a separate node, fed from the log, the analytical work would have its own CPU, memory and I/O, and the transactional node would pay only for shipping its log.

That second placement is designed. The node role and the selection of tables to mirror are in place; the learner node that receives the log over the network is yet to be built. Today the columnar store is maintained in process, on the node that takes the writes. The design is also why the columnar store is a log consumer: it reads log entries, and on a learner node the same entries arrive over the network. Bootstrapping a remote learner (today a newly mirrored table is copied from the local row store) is part of the designed work.

\subsection{Analytics beyond the live tables}\label{sec:6.4}

Not all of an enterprise's data comes from its own transactions. Event streams from outside the database (clicks, telemetry, logs, events of other systems) arrive at volumes far beyond what a transactional log should carry, and much analytical data already sits in a data lake. For these Zeta has a second ingest path by design, not a log consumer: an event store writes append-only event tables to Apache Iceberg in object storage, where external engines can read them too, and Iceberg and Parquet data can be queried in place. Event rows are buffered in the transaction that writes them and written to Iceberg when it commits; a transaction writes either event tables or ordinary ones, not both. Parquet files can be read in the default build of the server; the event store and Iceberg are options of the build. With another option a pool of workers can share a query: each scans, joins or aggregates its part of the Iceberg files, so that this side scales on its own, apart from the transactions. The log carries the database's own transactions, and external data enters where it already lives.

\section{Scaling out with transaction state only in the log}\label{sec:7}

\subsection{Two axes}\label{sec:7.1}

Distributed and cloud databases are usually compared on where their durable data lives: on local disks, on a disaggregated storage service, or in object storage. A second axis decides the cost of the common case: where \emph{transaction state} lives. A single-node database keeps it on that node, where looking it up is cheap. CockroachDB, YugabyteDB and TiDB keep it in a distributed, durable structure that other transactions consult. Zeta keeps it only in the log.

These three are often called Spanner's lineage. That is true of how they place data: ranges of keys, each replicated by a consensus group. It is not true of their transaction protocol, which has the shape of an earlier Google system, Percolator~\cite{Percolator}:

\begin{itemize}
\item \textbf{Percolator} added transactions to Bigtable from the outside, as a client library. A transaction writes its uncommitted values and its locks into the data store itself, beside the data. One of the locks, the primary, stands for the whole transaction: replacing it with a write record is the commit, and whoever meets another of its locks goes to the primary to learn the outcome. Locks that a failed transaction leaves behind are cleaned up later, by those who meet them.
\item \textbf{Spanner} does none of that~\cite{Spanner}. A transaction's writes stay buffered at the client until commit. Locks are in a lock table at the leader of each group. Two-phase commit runs between groups by prepare and commit records in their replicated logs. A snapshot read that a prepared transaction could affect waits at the replica, by a rule on timestamps; it asks no one for a status.
\end{itemize}

TiDB names Percolator as its model~\cite{TiKV-PC}. CockroachDB and YugabyteDB name Spanner as their inspiration~\cite{CRDB-FAQ,YB-G}, and each has moved away from Percolator in important ways (records replicated by consensus, no central timestamp oracle, and in CockroachDB parallel commits). But the shape, as we read their documentation, is Percolator's: provisional values and locks stored in or beside the data, and one place, the transaction record or the status tablet, that others consult to learn whether they count. CockroachDB's own paper calls its protocol ``significantly different from Spanner's'' \cite{CRDB}, though there it is speaking of reads and clocks, not of where the status is kept.

The origin matters because the setting was different. Percolator was built to update a web index incrementally, and its authors say that its design was influenced by ``the lack of a requirement for extremely low latency'' \cite{Percolator}; much of what its descendants have added since is work to win that latency back. In where transaction state lives, Zeta is closer to Spanner than they are: buffered writes, prepare and commit records in the shards' logs, and a wait in place of a status lookup. It differs from Spanner in checking conflicts at commit unless a transaction asks for locks (\hyperref[sec:4.7]{\S4.7}), where Spanner's transactions lock, and in using a timestamp oracle and hybrid clocks instead of TrueTime.

\begin{table}[htbp]
\centering
\caption{\textbf{Two axes.}}
\label{tab:4}
\footnotesize
\setlength{\tabcolsep}{0.008\linewidth}
\renewcommand{\arraystretch}{1.12}
\begin{tabular}{@{}L{0.27\linewidth}L{0.2\linewidth}L{0.25\linewidth}L{0.2\linewidth}@{}}
\toprule
 & \textbf{local storage} & \textbf{disaggregated storage} & \textbf{object storage} \\
\midrule
single-node transaction state & PostgreSQL, MySQL, DB2 & Aurora, Socrates, AlloyDB & Lakebase \\[0.25em]
status kept with the data (Percolator's shape) & CockroachDB, YugabyteDB, TiDB &  & TiDB X \\[0.25em]
transaction state in the shards' logs & \textbf{Zeta}, FoundationDB & Spanner, Aurora DSQL & Zeta, designed (\hyperref[sec:7.6]{\S7.6}) \\
\bottomrule
\end{tabular}
\end{table}

Aurora DSQL is the nearest commercial design: adjudicators decide each transaction by optimistic concurrency control at commit, running a cross-adjudicator protocol when its writes span several, and what goes into the journal is committed transactions, which storage replicas apply without any atomic commitment protocol of their own~\cite{DSQL}.

Two things follow from the table. These systems solve different problems: Aurora makes one writer's storage elastic, and CockroachDB makes writes shard. And among production systems, the row Zeta aims for, transaction state in the log over disaggregated or object storage, is occupied, as far as we know, only by proprietary SQL services. FoundationDB, an open key-value store with separate log and storage servers, comes close, and in research the idea has a longer history (\hyperref[sec:11]{\S11}). TiDB X, the cloud version of TiDB, keeps its data in object storage~\cite{TiDB-X}; its documentation does not say that the transaction protocol has changed, so we leave it in TiDB's row.

\subsection{Where transaction state lives, and who consults it}\label{sec:7.2}

\begin{figure}[htbp]
\centering
\makebox[\linewidth][c]{\includegraphics[width=1.12\linewidth]{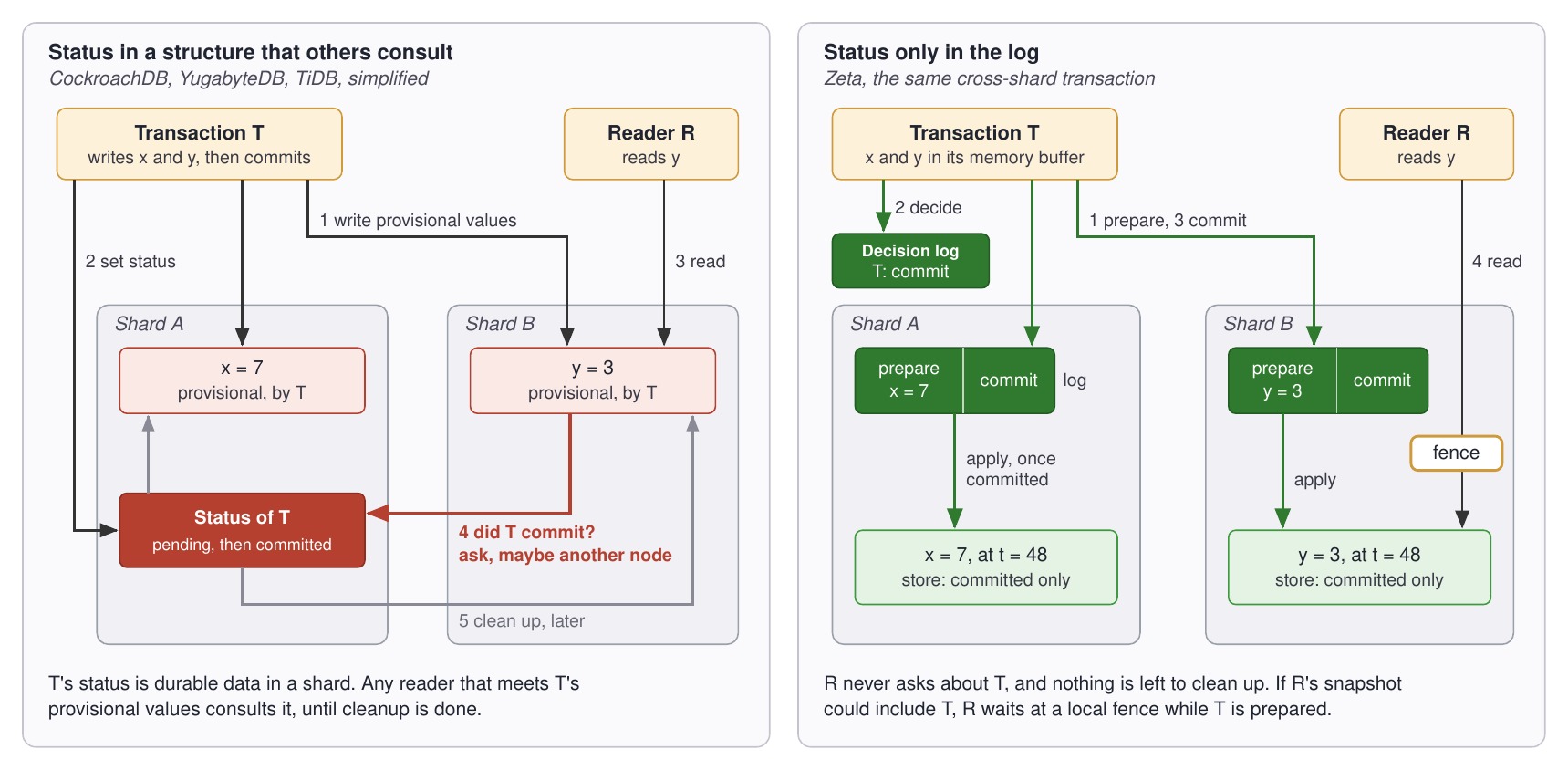}}
\caption{\textbf{The same cross-shard transaction in two designs.} Left, the design the three systems share, simplified: provisional values in the shards, and a status that readers look up until cleanup is done. \hyperref[tab:5]{Table~5} has what differs between them: YugabyteDB keeps the status in a separate status tablet, TiDB in the primary key's lock, and all three have a fast path that skips most of this when a transaction stays in one range or tablet. Right, Zeta: prepare and commit are entries in each shard's log, and the stores receive committed values only.}
\label{fig:3}
\end{figure}

\hyperref[tab:5]{Table~5} compares the commit paths as each system documents them, and \hyperref[fig:3]{Figure~3} draws the difference.

\begin{table}[htbp]
\centering
\caption{\textbf{Transaction state in four systems.}}
\label{tab:5}
\footnotesize
\setlength{\tabcolsep}{0.008\linewidth}
\renewcommand{\arraystretch}{1.12}
\begin{tabular}{@{}L{0.13\linewidth}L{0.19\linewidth}L{0.19\linewidth}L{0.19\linewidth}L{0.23\linewidth}@{}}
\toprule
 & \textbf{CockroachDB} & \textbf{YugabyteDB} & \textbf{TiDB / TiKV} & \textbf{Zeta} \\
\midrule
fast path & one-phase commit when all writes are in one range & single-row and single-shard transactions skip the status tablet & one-phase commit when all keys are in one region & every single-shard commit (but in a cluster today an indexed write is usually two-shard, \hyperref[sec:7.5]{\S7.5}) \\[0.25em]
otherwise & write intents and a transaction record; parallel commits & provisional records and a status tablet & Percolator: prewrite locks; the primary lock carries the status & two-phase commit over the shards' logs \\[0.25em]
where status lives & the transaction record, in the range of the transaction's first key & the status tablet of a transactions table & the primary key's lock, then its commit record & the log; the coordinator's decisions in its own log \\[0.25em]
after commit & intents resolved asynchronously & provisional records applied to the regular store & secondary locks committed asynchronously & nothing left to resolve \\[0.25em]
a reader that meets another transaction's unresolved write & looks up the writer's record & looks up the status tablet & checks the primary lock & never meets one; while a cross-shard transaction is prepared, a statement on a table it wrote, whose snapshot could include it, waits on that participant's per-table fence \\
\bottomrule
\end{tabular}
\end{table}

The difference that matters most is the last row of \hyperref[tab:5]{Table~5}. In the three designs the status structure is consulted not only by the transaction that owns it but by every reader that meets its unresolved writes and whose snapshot could include them, until cleanup has run, and the record may be on another node. One transaction's distributed machinery is a cost to the others. In Zeta uncommitted writes never reach the stores, so a reader never has to ask whether a version it found committed. There is one wait, which Spanner has too, the price of two-phase commit: while a cross-shard transaction is prepared on a participant, a statement there that reads or writes a table it wrote, on a snapshot recent enough that the transaction might fall inside it, waits until it is decided; writers of the keys it prepared are refused; and garbage collection stops at its snapshot. The wait is local and held in memory. It lasts until the decision arrives, or, if the coordinator is lost for good, until an operator resolves the transaction (\hyperref[sec:7.4]{\S7.4}). This fence is per table, which is coarser than per-key intents.

When do the fast paths apply? A row is placed by its primary key and an index entry by its indexed value, so the two meet in one range only while the table is small. CockroachDB says so directly: a table and its secondary indexes start in one range, and once the table is split ``it's likely that the table and secondary indexes will be stored in separate ranges'' \cite{CRDB-DL}. TiDB gives each table its own region by default, and its row and index keys share the table's prefix, so a small table and its indexes commit in one phase; YugabyteDB can colocate a database's small tables and their indexes in one tablet. The fast paths therefore serve small tables well, and the distributed path is the norm for large tables, which are the reason to shard.

These systems have not stood still, and we credit the convergence. CockroachDB now buffers an explicit transaction's writes on the gateway until commit, which is close to Zeta's buffered write set; it is generally available since v26.2 and on by default for explicit serializable transactions~\cite{CRDB-TL,CRDB-REL}. If the writes then fall in one range, they can commit in one phase; if they span ranges, they still become intents and a transaction record at commit. TiDB's asynchronous commit and one-phase commit shorten its path, and all three have fast paths for transactions that stay in one range or tablet. The common-case gap is narrower than when Zeta began. What remains is the state to clean up after a commit and the lookups on the read path.

\subsection{The single-shard path}\label{sec:7.3}

A transaction whose writes, locks and unique claims all route to one shard commits as in \hyperref[sec:4]{\S4}: one append to that shard's log, with no coordinator record. It does not know it runs in a cluster.

\subsection{The cross-shard path}\label{sec:7.4}

A transaction that touches several shards runs two-phase commit across the shards' commit pipelines. Prepare and commit records go into each participant's log, and a participant votes for the commit only once its prepare record is on disk; the coordinator's decisions go into its own checksummed log, and a commit is acknowledged only once its decision is durable. A coordinator that restarts re-drives decided commits and aborts undecided ones. A transaction left in doubt, because its coordinator is gone for good, holds what \hyperref[sec:7.2]{\S7.2} describes on each participant until an administrator resolves it, with one SQL call on each of them (\hyperref[sec:8]{\S8}); it is visible in a system view meanwhile. None of this is a table in user keyspace. Both sides of the protocol, the participant's prepared keys and the coordinator with its recovery, are modelled in TLA+ (\hyperref[sec:10]{\S10}).

\subsection{What is different today, in a cluster}\label{sec:7.5}

The argument of \hyperref[sec:4.2]{\S4.2}, that a row and its index entries are one log entry, holds on one node. In a cluster it does not yet: an index entry is routed by its own key, like a row, and under any real split of the key space the index entries of a table live on other shards than its rows. So an ordinary insert into an indexed table is a transaction of at least two shards today, which is the same problem CockroachDB, YugabyteDB and TiDB have. A unique index's claim is routed by the value, and a value owned by another shard takes the transaction there too, as in any design whose unique keys do not include the key that places rows.

The fix is designed: place a non-unique index entry with its row, a local index, so that the write stays on the row's shard. Its price is the standard one for local indexes: a lookup through such an index has to ask every shard. Until then, Zeta's advantage in a cluster is on the read path and after commit, not in how many shards an indexed write touches.

\subsection{Status, and the way to disaggregated storage}\label{sec:7.6}

Distributed Zeta is experimental. Two-phase commit, coordinator recovery, in-doubt resolution and key-range routing are built and tested. Replicating a shard's log is yet to be built, so for now a shard is as durable as the disk that it is on; the systems in \hyperref[tab:5]{Table~5} replicate every range. The shard map is static, and rebalancing between shards is yet to be built; the catalog can be replicated over Raft behind a feature that is off by default; branching is refused on more than one node. Readers' freshness across nodes uses hybrid logical clocks carried in request headers, partly built. Moving the log and the stores onto disaggregated or object storage is designed and yet to be built: since every store is already a view of the log, the step is to make the log a shared service and let stores be rebuilt from it on any node.

One rule holds for all of this work: the coordinator's state stays in the log. If it moved to a table that other transactions read, Zeta would have the same costs as the other systems in \hyperref[tab:5]{Table~5}.

\section{Operated by agents}\label{sec:8}

\subsection{SQL is the control plane}\label{sec:8.1}

An agent that can connect to a database and knows PostgreSQL should be able to operate it without a shell. Zeta's operational surface is therefore SQL: system views to observe and diagnose, functions and statements to act, with descriptive results rather than a bare success flag, and an order of use, read before write. \hyperref[tab:6]{Table~6} groups what exists.

\begin{table}[htbp]
\centering
\caption{\textbf{The operations surface (built).}}
\label{tab:6}
\footnotesize
\setlength{\tabcolsep}{0.008\linewidth}
\renewcommand{\arraystretch}{1.12}
\begin{tabular}{@{}L{0.17\linewidth}L{0.8\linewidth}@{}}
\toprule
\textbf{Purpose} & \textbf{Views, functions and statements} \\
\midrule
observe & \code{pg\_\allowbreak{}stat\_\allowbreak{}zeta} (engine counters, applied and current timestamps), \code{pg\_\allowbreak{}stat\_\allowbreak{}activity}, \code{pg\_\allowbreak{}stat\_\allowbreak{}statements}, \code{pg\_\allowbreak{}stat\_\allowbreak{}user\_\allowbreak{}tables}, partition and plan-node views, size functions \\[0.25em]
diagnose & \code{EXPLAIN ANALYZE}; views of full-text index state, of online re-keying, of optimizer decisions, of replication slots and publications, of in-doubt distributed transactions \\[0.25em]
tune & an index advisor, an automatic tuning call, \code{ANALYZE}, per-session settings such as \code{statement\_\allowbreak{}timeout} \\[0.25em]
maintain & \code{VACUUM} (version garbage collection, compaction, columnar flush), partition split and merge, scheduled jobs (\code{pg\_\allowbreak{}cron}-style, kept in memory and lost on restart), cancelling a session's statement \\[0.25em]
back up and recover & \code{SELECT pg\_\allowbreak{}backup(\textquotesingle{}<absolute path>\textquotesingle{})} with a status view; resolving an in-doubt distributed transaction, with one call per shard; restore and point-in-time recovery from the command line \\[0.25em]
try and undo & statement-level atomicity, savepoints, branches (\hyperref[sec:8.2]{\S8.2}) \\
\bottomrule
\end{tabular}
\end{table}

The defaults are chosen for an operator that may be wrong: a backup needs an absolute path, a restore refuses a directory that is not empty, and resolving an in-doubt transaction is refused inside a transaction block and needs superuser rights. Still to come are a view of how far the applier is behind (today an agent computes it from two columns of \code{pg\_\allowbreak{}stat\_\allowbreak{}zeta}, or reads it from the server's readiness endpoint) and terminating another session over the PostgreSQL protocol.

\subsection{Trying and undoing, at three grains}\label{sec:8.2}

Agents try things, and some of what they try is wrong. Zeta gives them undo at three grains.

\begin{itemize}
\item \textbf{A statement.} Through the embedded API and under MySQL semantics, a statement that fails inside a transaction is undone alone, and the transaction carries on and can commit: one bad statement does not cost the work before it. The undo reaches every kind of effect a statement can have, rows, schema changes made inside the transaction, sequences and side indexes, and it is checked by a test matrix that runs each kind of effect through a failure, a rollback, a rollback to a savepoint and a restart, on every storage engine. Over the PostgreSQL protocol the engine keeps PostgreSQL's rule instead: after an error the transaction is aborted until the client rolls it back.
\item \textbf{A savepoint.} \code{ROLLBACK TO SAVEPOINT} undoes back to a point within a transaction; schema changes made inside a transaction roll back with it.
\item \textbf{A branch.} A migration, a bulk fix or an experiment can be run on a branch, checked, and merged or dropped (\hyperref[sec:5.3]{\S5.3}).
\end{itemize}

\subsection{A richer operator interface}\label{sec:8.3}

The next step for operators is designed: structured events an agent can subscribe to, an MCP server in front of the operational surface, runbooks kept as data, and views of analytical routing, caches, spilling and maintenance. It is yet to be built.

\subsection{Security}\label{sec:8.4}

A database that agents operate needs to know who is asking and to limit what each may do, all the more because the same agent may write a query and run it.

\textbf{Connections.} The PostgreSQL listener takes password logins by SCRAM-SHA-256 and encrypts with TLS. Key exchange can be post-quantum: a TLS 1.3 client that prefers the hybrid of X25519 and ML-KEM-768 gets it, so traffic recorded today is not readable by a quantum computer built later. (Certificates are still signed with classical algorithms.) TLS on the MySQL listener is yet to come. A new server lets anyone in without a password, until one is set; for that reason it listens on the local address unless told otherwise.

\textbf{Roles and privileges.} Role-based access control is being built, one model in the engine with PostgreSQL's rules at its core. The PostgreSQL and MySQL interfaces will translate to it, so that a user has the same access whichever way they connect. Roles, memberships, a password per role and owners of objects are built, and \code{GRANT} and \code{REVOKE} are recorded; checking the privileges comes next. Two choices in the design matter for agents. What a statement needs will be collected before it is planned and compared each time it runs, so a revoked right stops the next execution of a prepared statement. And a statement that reaches a server without a role is an error, never a pass; this part is built. Until privileges are enforced, only a superuser can log in, and a deployment should give an agent a database of its own.

\textbf{Limits on damage.} The undo of \hyperref[sec:8.2]{\S8.2} is a safety measure too: a branch lets an agent's change be checked before it reaches the main line. An audit log is available. An embedded database has no listener unless its host opens one, and trusts that host.

\section{Form factors that follow agents' form factors}\label{sec:9}

The Zeta family is one codebase compiled to several targets~\cite{ZL}~\S3.1. What is new here is the reason for the set: each form factor matches a place agents run (\hyperref[tab:7]{Table~7}).

\begin{table}[htbp]
\centering
\caption{\textbf{Where agents run, and the Zeta form factor for each.}}
\label{tab:7}
\footnotesize
\setlength{\tabcolsep}{0.008\linewidth}
\renewcommand{\arraystretch}{1.12}
\begin{tabular}{@{}L{0.23\linewidth}L{0.36\linewidth}L{0.36\linewidth}@{}}
\toprule
\textbf{Where the agent runs} & \textbf{Zeta form factor} & \textbf{Status} \\
\midrule
a browser tab & Zeta-Lite: WebAssembly, in-memory engine, snapshots to browser storage & released~\cite{ZL} \\[0.25em]
a developer's machine, a CLI, a desktop app & zeta-embedded: in-process library with a C interface & preview; in production as the store of the fleet hub that builds Zeta (\hyperref[sec:1.4]{\S1.4}) \\[0.25em]
a team of agents sharing memory & Zeta server: PostgreSQL and MySQL protocols, transactional or HTAP profile & binary release planned \\[0.25em]
a fleet in the cloud & Zeta cluster & experimental (\hyperref[sec:7.6]{\S7.6}) \\
\bottomrule
\end{tabular}
\end{table}

\begin{figure}[htbp]
\centering
\makebox[\linewidth][c]{\includegraphics[width=1.12\linewidth]{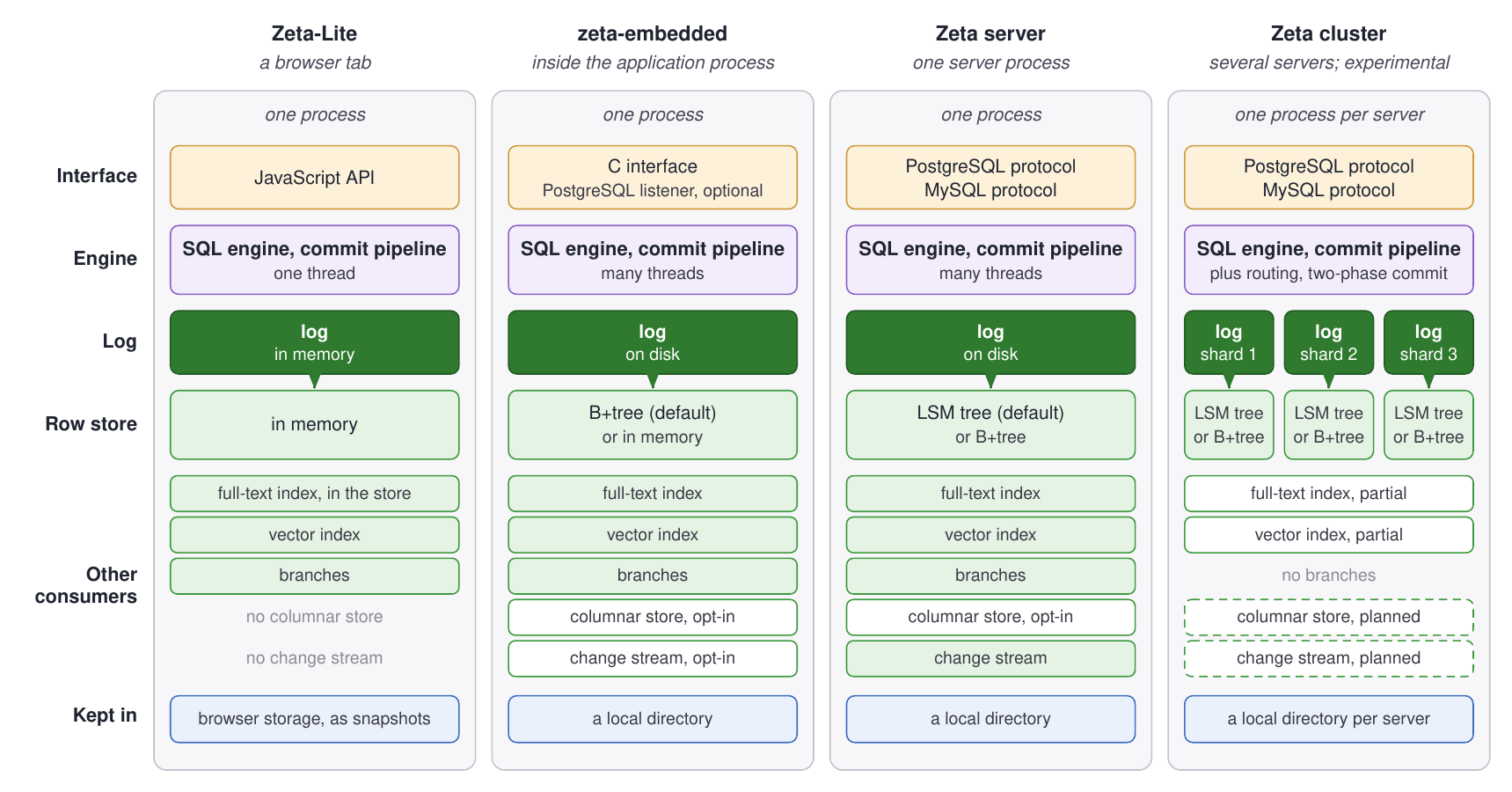}}
\caption{\textbf{One engine, four form factors.} Filled boxes are present by default, outlined ones are opt-in or partial, dashed ones are planned, and grey text marks what a form factor does not have. The engine, the commit pipeline and their order are the same everywhere; what changes is the interface, where the log and the stores are kept, which other consumers run, and, in the cluster, the number of logs. Zeta-Lite's full-text index is a GIN index in its row store, not a separate consumer; its own architecture is Figure~1 of~\cite{ZL}.}
\label{fig:4}
\end{figure}

\hyperref[fig:4]{Figure~4} puts the four side by side, with the same parts in the same places.

The cluster is the form factor with the most work ahead. Data that has outgrown one server is also the data that people want to analyze, so analytics belongs in the cluster: the columnar store, fed from the logs of the shards as from the one log of a server (\hyperref[sec:6.3]{\S6.3}), and beside it the external data in Iceberg and Parquet, for which the pool of workers exists already (\hyperref[sec:6.4]{\S6.4}). The change stream belongs there too. It has to merge the logs of the shards into one stream in the order of the commits. Whether a branch should span shards is open.

Zengram follows the same ladder: in the browser over Zeta-Lite~\cite{ZL-ZG}, embedded in an agent's process, and as a hub for a fleet, with its database in the hub's process or on a server (\hyperref[sec:3.2]{\S3.2}). The property that makes the ladder possible is the one this report is about: since every form factor keeps transaction state in a log and treats its stores as views, the same engine scales down to a browser tab by choosing an in-memory store and no network, and up to a cluster by distributing the log.

\section{Formal methods}\label{sec:10}

Whether a database keeps its promises depends on a few protocols: how a transaction commits, and how shards or replicas agree. A test runs the interleavings that happen to come up, and in these protocols the errors are in the ones that hardly ever do. So a model of each protocol is part of how Zeta is engineered. We write them in TLA+ and let its model checker, TLC, go through every interleaving within small bounds: two or three transactions on one or two keys, one crash, one lost message. Amazon has worked this way for its services for years~\cite{AWS-FM}, and MongoDB for its distributed transactions~\cite{MongoDB-TLA}. \hyperref[tab:8]{Table~8} lists our models.

\begin{table}[htbp]
\centering
\caption{\textbf{The models.} The last column is the number of distinct states in the largest run. (The largest run of the serializable reads has searches by condition only; smaller ones have reads by key too.)}
\label{tab:8}
\footnotesize
\setlength{\tabcolsep}{0.008\linewidth}
\renewcommand{\arraystretch}{1.12}
\begin{tabular}{@{}L{0.14\linewidth}L{0.34\linewidth}L{0.34\linewidth}L{0.11\linewidth}@{}}
\toprule
\textbf{Model} & \textbf{What it covers} & \textbf{What holds} & \textbf{States} \\
\midrule
commit & the conflict check at commit, the log, the stores that follow it & no update is lost; the log is in commit order & 623,949 \\[0.25em]
serializable reads & reads by key and by condition (\hyperref[sec:4.6]{\S4.6}), compared at commit while others commit & the committed transactions fit into a serial order; in two smaller runs also that nobody is refused without a reason & 25,054,809 \\[0.25em]
prepared keys & two-phase commit on one shard, next to transactions of that shard alone & no update is lost & 26,841 \\[0.25em]
coordinator & its decision log, lost messages, a crash and the recovery & all shards get the same decision, and all get it in the end & 557,778 \\[0.25em]
Raft extensions & votes, election, replication and changes of membership in OpenRaft & no two leaders with one identity; no committed entry is lost; no two quorums decide differently & 2,158,585 \\
\bottomrule
\end{tabular}
\end{table}

\textbf{What they found.} Four errors in the engine, each fixed since, with a test that replays it:

\begin{itemize}
\item When a two-phase commit was given up, its mark on a key was removed, and with it the record of an earlier commit to that key. A third transaction could then overwrite the earlier one without a conflict. The checker needed nine steps to show it.
\item A transaction could begin before the row store had everything below its snapshot, and read one row twice with two results. It waits for the store at its start now.
\item Two cases in which a serializable transaction missed a conflict, both on a node that also takes commits coordinated elsewhere. They came up when we compared the model with the code, rule by rule.
\end{itemize}

\textbf{What a model that finds nothing is worth.} An early version of the coordinator's model held because, by a mistake in one line, it could never reach a commit. A review noticed it, not the checker. So we also take rules away. The model of serializable reads runs once without each of fourteen rules of the implementation, and each time it has to find a history that fits into no serial order.

\textbf{Raft.} Where Zeta replicates by consensus, today the catalog (\hyperref[sec:7.6]{\S7.6}), it uses the OpenRaft library. OpenRaft goes beyond the published protocol: more than one leader can be elected in a term, told apart by their node, and a change of membership can pass through a joint group of several configurations. We have modelled these extensions, and the safety properties of Raft hold for them within the bounds~\cite{OpenRaft-TLA}. The models follow OpenRaft's current source, which is newer than the release that Zeta uses.

\textbf{What they do not show.} A model is checked within its bounds, and it is a model: that the code does the same is for people and tests to check. Our models of the engine name the code that their steps stand for, so that the two can be compared, and compared again when the code changes. Row locks (\hyperref[sec:4.7]{\S4.7}) are not in the models: what may commit does not depend on them. Two models are still to come: transactions with keys on several shards, from the first read to the last commit, and the replication of a shard's own log.

\section{Related work}\label{sec:11}

\textbf{Data systems for agents.} Liu et al. argue that data systems should be redesigned for agents, whose ``agentic speculation'' (many redundant, heterogeneous, steerable probes) differs from human workloads, and call for agent-first architectures including memory stores~\cite{Overlords}. Ang et al. describe agentic data environments, the files, APIs and system state an agent acts on, as substrates that should bound the cost of an agent's failure~\cite{ADE}. Zeta takes the same view from the engine side; its contribution is an engine whose versioned log gives agents branches, history and undo without a separate mechanism.

\textbf{Branching.} Copy-on-write branching is active industrial work. Neon branches PostgreSQL at the storage layer, and agent platforms build checkpoints on its snapshots~\cite{Neon}; Lakebase, the same database in Databricks' platform, adds transactional-analytical access over open lake storage, and reports that agents now create about four times as many databases as people~\cite{Lakebase}; Dolt versions a SQL database like a Git repository, with merge~\cite{Dolt}. BranchBench evaluates such systems and finds the trade-off they make, fast creation against reads that slow as branches deepen, or the reverse~\cite{BranchBench}. Zeta's branches are a fork timestamp over the log~\cite{ZL}; we claim no novelty for branching, and its measurement against BranchBench is yet to come.

\textbf{Agent memory.} MemGPT manages context in tiers like an operating system~\cite{MemGPT}; Mem0 extracts, consolidates and retrieves facts, with a graph variant~\cite{Mem0}; Zep's Graphiti is a temporally aware knowledge graph~\cite{Zep}. These are frameworks over a store; Zengram is one too~\cite{ZL-ZG}, and Zeta is the store.

\textbf{The log as the database.} That the log is the truth and the pages follow is the principle of write-ahead logging, in the form ARIES gave it~\cite{ARIES}. Aurora pushed redo processing to storage, so that ``the log is the database'' and pages are a cache of log applications~\cite{Aurora}; Socrates separated durability, in the log, from availability, in storage~\cite{Socrates}. Both keep a single writer's transaction state on that writer. Keeping \emph{transaction} state in a log, and deciding commits there, has a longer history. Hyder logs each transaction's updates in one record and lets every server decide commit by replaying the log with optimistic concurrency control~\cite{Hyder}; Tango builds transactional data structures over the CORFU shared log, deciding commits as records are read~\cite{Tango}; Calvin orders transaction inputs deterministically and replicates them rather than their effects~\cite{Calvin}. FoundationDB unbundles a transactional store into resolvers that check conflicts in memory against recently committed writes, transaction logs that make commits durable, and storage servers that apply from the logs and serve reads~\cite{FDB}, which is the closest open design to Zeta's commit path. Aurora DSQL is the current commercial design of this kind~\cite{DSQL}. Zeta's design point is one PostgreSQL-compatible engine across form factors in which the log decides, as it does in a single-server database, with conventional two-phase commit only where a transaction spans shards.

\textbf{Transactions across databases.} GRIT, which the author worked on with colleagues at eBay, addresses a different setting: transactions that span the separate databases of several microservices, with a transaction manager in front of each database and a global decision across them~\cite{GRIT}. Zeta is one database, and its shards are its own. A participant checks a transaction against an in-memory index of recently committed and prepared keys, holds those keys until the decision, and records the prepare and the commit in its own log (\hyperref[sec:7.4]{\S7.4}).

\textbf{Distributed SQL.} Spanner introduced externally consistent transactions over Paxos groups with two-phase commit across them~\cite{Spanner}. CockroachDB~\cite{CRDB}, YugabyteDB and TiDB took its sharding over consensus groups, with a transaction protocol of Percolator's shape~\cite{Percolator} (\hyperref[sec:7.1]{\S7.1}); \hyperref[sec:7.2]{\S7.2} compares their commit paths from their own documentation~\cite{CRDB-TL,YB-IO,TiKV-PC}.

\textbf{HTAP.} \hyperref[sec:6.1]{\S6.1} places Zeta among the three ways to serve both workloads: one engine~\cite{HyPer}, a columnar copy inside the transactional system~\cite{Oracle-IM,SQLServer-HTAP,AlloyDB}, and a separate replica fed from a log or change stream~\cite{TiDB-HTAP,F1-Lightning}, the family that Zeta belongs to.

\textbf{Query languages for models.} See~\cite{P} for a review of text-to-SQL and of query languages designed for models.

\section{Status and roadmap}\label{sec:12}

The sections above say of each part whether it is built, designed or planned, as of December 2026. The work ahead:

\begin{itemize}
\item \textbf{Releases.} Zeta-Lite and the Zengram-Lite bundle are out. zeta-embedded and then the server follow as binaries. The engine's source is not public, and whether it will be is undecided, so for now a reader can try the engine in its browser form only.
\item \textbf{Access control}: checking the privileges of \hyperref[sec:8.4]{\S8.4}, and TLS on the MySQL listener.
\item \textbf{The cluster}: index entries placed with their rows (\hyperref[sec:7.5]{\S7.5}), so that an indexed write stays on one shard; replication of each shard's log; then rebalancing, the columnar store and the change stream over all shards (\hyperref[sec:9]{\S9}).
\item \textbf{Models} of transactions with keys on several shards, and of the replication of a shard's log (\hyperref[sec:10]{\S10}).
\item \textbf{Analytics on its own node} (\hyperref[sec:6.3]{\S6.3}), fed by the log over the network. In process it is opt-in, because it costs the write path.
\item \textbf{Large transactions}: writes past the memory limit spilled to the log (\hyperref[sec:4.6]{\S4.6}).
\item \textbf{The catalog in the log}: catalog rows are still written to the store beside it (\hyperref[sec:4.3]{\S4.3}).
\item \textbf{The log and stores on shared storage} (\hyperref[sec:7.6]{\S7.6}).
\end{itemize}

Two defaults are deliberate. Durability is periodic unless synchronous commit is on (\hyperref[sec:4.1]{\S4.1}), and compatibility with PostgreSQL and MySQL is of syntax and observable results, with the differences documented (\hyperref[sec:3.4]{\S3.4}).

\section{Conclusion}\label{sec:13}

Zeta keeps transaction state in one place, the log, and serves reads from stores that consume it; data from outside the database enters where it already lives. Agents meet such a database in two roles. For the enterprise applications they build and run, it is a general, compatible database for business data at volume, designed to scale out and to keep analytics apart from transactions. For their own state, it matches what they keep and need: history that is appended, and branches of the whole database that copy no data and can be thrown away. For scale, a commit on one shard is one append that leaves nothing behind, and readers never ask another node whether what they found committed. The cluster that this is for is experimental today, and analytics on a node of its own is designed. The protocols that all of it rests on are modelled in TLA+ as well as tested, and the models have found real errors. Writing the engine from scratch let the log be the center of the design; the engine stays compatible with what models already know, and what is specific to agents lives above it, in Zengram and Pipette.

\end{document}